%% file: iam_arxiv.tex
\documentclass[twocolumn]{article} 
\usepackage{graphicx} 
\usepackage{amsmath}
\usepackage{amssymb}
\usepackage{amsfonts}
\usepackage{array,booktabs}
\usepackage{enumitem}
\usepackage[letterpaper,margin=0.70in,columnsep=0.20in]{geometry}
\usepackage{tikz}
\usepackage{fancyhdr}
\usepackage[hidelinks]{hyperref}
\usepackage{orcidlink}

\newif\ifincludepumpexample
\includepumpexamplefalse

\setlist[itemize,enumerate]{topsep=3pt,itemsep=2pt,parsep=0pt}

\makeatletter
\renewcommand\section{\@startsection{section}{1}{\z@}%
  {-2.5ex plus -0.8ex minus -0.2ex}{1.2ex plus 0.2ex}%
  {\normalfont\Large\bfseries}}
\renewcommand\subsection{\@startsection{subsection}{2}{\z@}%
  {-2.0ex plus -0.6ex minus -0.2ex}{0.8ex plus 0.2ex}%
  {\normalfont\large\bfseries}}
\renewcommand\subsubsection{\@startsection{subsubsection}{3}{\z@}%
  {-1.6ex plus -0.5ex minus -0.2ex}{0.6ex plus 0.2ex}%
  {\normalfont\normalsize\bfseries}}
\renewcommand\paragraph{\@startsection{paragraph}{4}{\z@}%
  {1.5ex plus 0.4ex minus 0.2ex}{-0.7em}%
  {\normalfont\normalsize\bfseries}}
\makeatother

\title{A Mathematical Framework for Industrial Asset Maintenance and Policy Assessment}
\author{%
\makebox[\dimexpr\textwidth-2\tabcolsep\relax][c]{%
  \parbox[t]{0.48\textwidth}{%
    \centering
    Nianjun Zhou~\orcidlink{0000-0002-3473-6097}\\
    {IBM Software Innovation Lab}\\
    {Yorktown Heights, NY 10598 USA}\\
    {jzhou@us.ibm.com}
  }%
  \hfill
  \parbox[t]{0.48\textwidth}{%
    \centering
    Achille Fokoue-Nkoutche~\orcidlink{0000-0003-1137-1344}\\
    {IBM Software Innovation Lab}\\
    {Yorktown Heights, NY 10598 USA}\\
    {achille@us.ibm.com}
  }%
}%
}
\date{\today}

\newcommand{\shorttitle}{A Mathematical Framework for Asset Maintenance}
\begin{document}

\maketitle

\input{sections/abstract}

\input{body}

\begingroup
\fontsize{10}{10.5}\selectfont
\let\originalthebibliography\thebibliography
\renewcommand{\thebibliography}[1]{%
  \originalthebibliography{#1}%
  \setlength{\itemsep}{0pt}%
  \setlength{\parsep}{0pt}%
}
\bibliographystyle{plain}
\bibliography{references}
\endgroup

\end{document}

%% file: sections/abstract.tex
\begin{abstract}
Industrial asset management needs a principled way to assess maintenance decisions when
experiments on expensive equipment are impractical and operating histories differ. This
paper develops a mathematical framework for maintenance policy assessment:
the \emph{Industrial Asset Model} (IAM). It connects asset dynamics, failure risk,
partial observations, and maintenance interventions. Each failure mode has a
latent (unobserved) virtual age, a model-defined measure of accumulated
deterioration. Failure-risk laws use these ages, and maintenance can reduce
them by a specified fraction. A separate observation law represents condition
signals and findings available to a maintenance policy; an optional risk forecast
can be inferred from that information. A specified set of tasks allows policies to
select preventive, corrective, inspection, and condition-based interventions. The
transition and evaluation laws provide a common basis for comparative policy assessment using
reliability, availability, and cost measures, and for future policy optimization. The formulation
supports commissioning and in-service initial states. 
The policy optimization problem is outside the scope of this paper.
\end{abstract}

%% file: body.tex
\input{sections/introduction}
\input{sections/maintenance_context}
\input{sections/related_work}
\input{sections/methodology}
\input{sections/iam_math}
\input{sections/asset_failure_model}

\input{sections/observed_variables}
\input{sections/operational_kpi}
\input{sections/policy_decision}
\input{sections/discussion}

%% file: sections/introduction.tex
\section{Introduction}
\label{sec:introduction}

Industrial assets such as pumps, chillers, fans, compressors, and HVAC equipment must
deliver useful service despite aging, failures, and maintenance interventions. Maintenance
decisions include preventive tasks triggered by calendar time or accumulated use,
condition-based intervention prompted by evidence of degradation, and repair after
failure~\cite{barlow1960,dekker1996,grall2002,jardine2006,alaswad2017}. Operating use
can include runtime, throughput, operation cycles, or load-weighted exposure.

Controlled A/B tests of maintenance policies are often impractical on expensive equipment
in service. Trials can interrupt operations, and comparable assets may have different
operating and maintenance histories. Engineers cannot replay the same asset from an
identical condition to observe what would have happened under another policy. With limited
evidence from direct comparisons, maintenance decisions often rely on engineering judgment,
historical records, and rules of thumb.

A probabilistic predictive model allows alternative maintenance policies to be
assessed under a common modeled starting condition and operating scenario.
Sensors and inspections reveal only part of the asset's condition, so decisions
use information available at the time. A model
that predicts asset evolution under sequences of actions can serve as a world
model for decision support. Each comparison depends on the assumed dynamics,
observation laws, and intervention effects.

Published simulations compare maintenance decisions for industrial compressors,
mining equipment, and production lines~\cite{nordal2021,savolainen2021,gosavi2026}.
These studies show how simulation can inform maintenance decisions in specific
settings. The formulation developed here uses a common mathematical interface
for asset state, failure, observations, interventions, and outcomes across
asset types. Whether this interface improves reuse or policy prediction
requires empirical study.

This paper presents the Industrial Asset Model (IAM), a mathematical framework
for maintenance policy assessment that brings common maintenance practices into
one formulation. It represents preventive
maintenance, inspection, condition-based intervention, and corrective repair as actions
selected with the information available at each decision point. Its age and
restoration laws build on established virtual-age and imperfect-repair
models~\cite{kijima1989,doyen2004}. The formulation accounts
for uncertainty in asset condition, failure occurrence, and inspection outcomes. It links
alternative sequences of maintenance actions to reliability, downtime, and cost.
Physical relations among operating quantities are specified independently of monitoring;
when their inputs are reported, they can also provide derived observations.

The paper makes four contributions:
\begin{enumerate}
  \item It defines a parameterized state-transition model for failure mode-specific virtual
        ages~\cite{kijima1989,doyen2004}. The model also represents asset failure,
        downtime, and maintenance effects on age. It supports initialization
        at commissioning or for an asset already in service.
  \item It defines one interface for maintenance policies covering preventive
        tasks triggered by time or use, corrective repair after failure, and
        condition-based maintenance, with optional inspection and detection.
  \item It separates state-conditional failure probabilities from observed condition
        signals and decision-time risk forecasts, and distinguishes observations
        specified by their own law from those derived through physical relations.
  \item It defines trajectory-based reliability, availability, and cost measures
        for comparative policy assessment and formulates how these measures can guide
        constrained policy optimization.
\end{enumerate}

The framework specifies how to assess supplied maintenance policies.
Section~\ref{sec:maintenance-context}
introduces the maintenance decision context and related work.
Section~\ref{sec:methodology} presents the modeling workflow and specifies the
asset state, failure and observation laws, action selection, and policy comparison.
Section~\ref{sec:discussion} discusses strengths, limitations, and validation. The policy optimization problem is outside the scope of this paper.

%% file: sections/maintenance_context.tex
\section{Asset Maintenance Context and Related Work}
\label{sec:maintenance-context}

\subsection{Current Maintenance Practices}

Maintenance policies differ in what triggers an intervention.
Planned preventive maintenance (PM) can use thresholds on elapsed calendar time,
operating hours, run cycles, throughput, or accumulated load exposure as
triggers~\cite{barlow1960,dekker1996,tinga2010}. A reactive maintenance policy
selects corrective maintenance (CM) after a failure. Condition-based maintenance (CBM)
uses information about asset condition, often obtained through inspection or diagnosis,
to trigger an intervention before functional failure~\cite{grall2002,jardine2006,alaswad2017}.
Reliability-centered maintenance (RCM) provides a process for choosing a mix of maintenance
strategies for the asset and its failure modes~\cite{nowlan1978,moubray1997,sae_ja1011}.

Interpreting maintenance history requires consistent records of equipment, failure
modes, and interventions. ISO 14224 specifies these data categories for
petroleum, petrochemical, and natural-gas equipment, while Reeve and Burley
discuss coding failure modes in maintenance work orders~\cite{iso14224_2016,reeve2017failure}.
Consistent coding helps interpret failure modes and maintenance actions across
assets and supports comparison with observed outcomes.

In the IAM, an asset's action space lists the tasks it supports. A maintenance policy
selects a task using the information available at each decision point. One policy can
combine usage-triggered PM with a rule for CM after a reported failure.
The formulation below defines the policy and inspection interfaces and the
effects of actions on the asset state.

For a particular asset, an IAM instance specifies its state transition and
failure-risk laws, service conditions, available actions, observation law and
physical relations, and initial state. The initial state
may represent commissioning or an asset already in service. The formulation
below defines the interface for these inputs.

Table~\ref{tab:practice} summarizes current maintenance practices and relevant
standards. Figure~\ref{fig:architecture} shows how these practices enter the IAM:
the policy layer evaluates their triggers, and the intervention layer carries
out inspection, diagnostics, or service. The standards in the second part of
the table inform the choice of applicable tasks, diagnostic evidence, and
criteria for comparing policies for a particular asset.

\begin{table*}[t]
\centering
\renewcommand{\arraystretch}{1.15}
\caption{Current Maintenance Practices and Supporting Standards}
\label{tab:practice}
\begin{tabular}{@{}>{\raggedright\arraybackslash}p{0.29\linewidth}
                   >{\raggedright\arraybackslash}p{0.23\linewidth}
                   >{\raggedright\arraybackslash}p{0.42\linewidth}@{}}
\toprule
\textbf{Practice or standard} & \textbf{Trigger or purpose} & \textbf{Role in the IAM} \\
\midrule
\multicolumn{3}{@{}l}{\textit{A. Current maintenance practices}} \\
\addlinespace
Preventive Maintenance (PM)~\cite{barlow1960,dekker1996,tinga2010} &
Calendar-time or accumulated-use threshold &
Calendar time, runtime, cycles, throughput, or load exposure can make a
scheduled service task due; service can reduce virtual age for the targeted modes. \\
\addlinespace
Corrective Maintenance (CM) &
Reported failure &
Corrective work aims to restore function and can also affect virtual age. \\
\addlinespace
Inspection~\cite{christer1984,wang2012} &
Scheduled or prompted by an observed signal &
Checks for signs of a fault and reports a finding for a later decision. \\
\addlinespace
Diagnostics (standalone or bundled) &
Abnormal signal or reported failure &
Investigates the cause or affected mode. A standalone diagnostic task
uses the inspection category. \\
\addlinespace
Condition-Based Maintenance (CBM)~\cite{grall2002,jardine2006,alaswad2017} &
Observed condition or inspection result &
A targeted service task responds to evidence of degradation before functional failure. \\
\midrule
\multicolumn{3}{@{}l}{\textit{B. Standards relevant to model specification and evaluation}} \\
\addlinespace
SAE JA1011 (2024)~\cite{sae_ja1011} &
Reliability-centered maintenance &
Use asset functions, failure modes, and consequences to select applicable tasks. \\
\addlinespace
ISO 13379-1:2025~\cite{iso13379} &
Machine condition monitoring and diagnostics &
Choose diagnostic methods suited to the available measurements and the faults of interest. \\
\addlinespace
ISO 55001:2024~\cite{iso55001} &
Asset management objectives and decision criteria &
Contextualize reliability, availability, and cost measures within
asset-management objectives; the standard does not prescribe these IAM-specific
KPIs. \\
\bottomrule
\end{tabular}
\end{table*}

%% file: sections/related_work.tex
\subsection{Related Work}
\label{sec:related-work}

Reliability theory, maintenance practice, simulation, and digital twins inform
the IAM formulation. Peer-reviewed reliability and simulation studies provide
scientific context; standards and practitioner publications describe industrial
practices and terminology. These sources play different roles in the formulation.

\textbf{Reliability and maintenance models} provide the mathematical basis for
system reliability~\cite{rausand2004reliability}, imperfect repair and virtual
age~\cite{kijima1989,doyen2004}, and maintenance policy
comparison~\cite{barlow1960,dekker1996,wang2002,dejonge2020}. These results
inform the IAM's component laws. Its mode-specific state and common policy
interface are modeling choices specified in the sections that follow.

\textbf{Asset management and maintenance practice} place those choices in an
operational context. ISO 55000 and Hastings describe asset management across
the asset life cycle~\cite{iso55000,hastings2021}. Reliability-centered and
condition-based maintenance distinguish inspection, diagnosis, and restoration
tasks~\cite{nowlan1978,moubray1997,sae_ja1011,grall2002,jardine2006,alaswad2017}.
These practices motivate the IAM's intervention categories and its distinction
between information gathered and maintenance actions taken.

\textbf{Maintenance simulation and digital twins} already support policy
comparison in specific settings. Nordal and El-Thalji simulate mixed maintenance
strategies for an industrial compressor~\cite{nordal2021}. Savolainen and
Urbani combine discrete-event simulation with an economic model for mining
equipment~\cite{savolainen2021}. Gosavi and Gosavi use a simulation-based
digital twin and reinforcement learning for production-line maintenance
scheduling~\cite{gosavi2026}. Dwight and coauthors present maintenance-planning
principles and case studies involving desalination equipment~\cite{dwight2026}.
The IAM specifies a parameterized state, observation, failure, action, and
outcome interface intended for use across asset types. Its reuse and predictive
validity across assets remain open empirical questions.

\textbf{AI-enabled digital twins and world models} motivate different parts of
the proposed decision loop. Digital twins link physical assets and digital
representations~\cite{grieves2014digitaltwin}; AI-enhanced maintenance twins
use condition data to support diagnosis and decisions~\cite{chen2025}.
Learned world models use predictive dynamics to inform actions~\cite{ha2018world}.
A broader review discusses digital twins as part of emerging Physical AI systems
in cyber-physical settings~\cite{biswas2026}. This literature motivates a
future sensor-connected decision loop for industrial maintenance. The IAM
specifies transition and observation laws and maintenance policy evaluation;
learning and empirical assessment remain open research questions.

%% file: sections/methodology.tex
\section{Methodology and Mathematical Formulation}
\label{sec:methodology}

The IAM compares alternative maintenance policies from a common initial
asset condition under a specified operating scenario. Within a trajectory,
the policy layer selects the next action from the available decision history
$\mathcal H_t$. Across
trajectories, the decision layer uses the resulting outcomes to compare
candidate policies or guide a search for a better one. Figure~\ref{fig:architecture}
shows how these two levels connect.
\input{sections/formulation_structure}

The following sections define the asset state, physical relations, failure
probabilities, observations, maintenance actions, and outcome measures shown in
Figure~\ref{fig:architecture}.

\paragraph{Formulation scope and parameters}
This paper defines the state transition, observation, policy, and evaluation
interfaces. An application supplies the initial condition, component laws,
and parameters for its asset. State estimation and calibration require
separate evidence and methods.

\subsection{Modeling Workflow}

The scenario specifies the initial state and operating inputs. Physical
relations determine other quantities from specified physical inputs, whether
or not those inputs are monitored. Failure laws evaluate one-step
probabilities from the current asset state and scenario. The physical transition
then advances operating exposure and failure mode-specific virtual ages. The same aggregation rule
summarizes mode failure probabilities by component or failure mechanism.

The observation layer reports selected condition signals, inspection findings,
and selected quantities derived through physical relations. Optional inference uses that information to
estimate hidden condition or a decision-time forecast $\hat p_t$; the physical
transition uses the state-conditional failure probability $p_t$. A maintenance policy $\pi$
selects an admissible action $a_t$ from the available history, and the
intervention law describes its effects.
The event order within a step is shown schematically by
\begin{equation}
s_t\longrightarrow o_t\longrightarrow a_t\longrightarrow s_{t+1}
\longrightarrow o_{t+1}.
\label{eq:event-order}
\end{equation}
Here $o_t$ is the observation vector supplied to the policy: it combines
reported state fields, condition variables, and inspection findings. It can
be incomplete or noisy, rather than a direct subvector of $s_t$. The arrows
indicate timing. The policy uses $o_t$ when choosing $a_t$;
the transition to $s_{t+1}$ uses $s_t$, $a_t$, and the interval's scenario input
$\zeta_t$, without using
$o_t$ directly.

Trajectory measures of reliability, availability, and cost define the basis for
comparative policy assessment and future constrained optimization.

%% file: sections/formulation_structure.tex
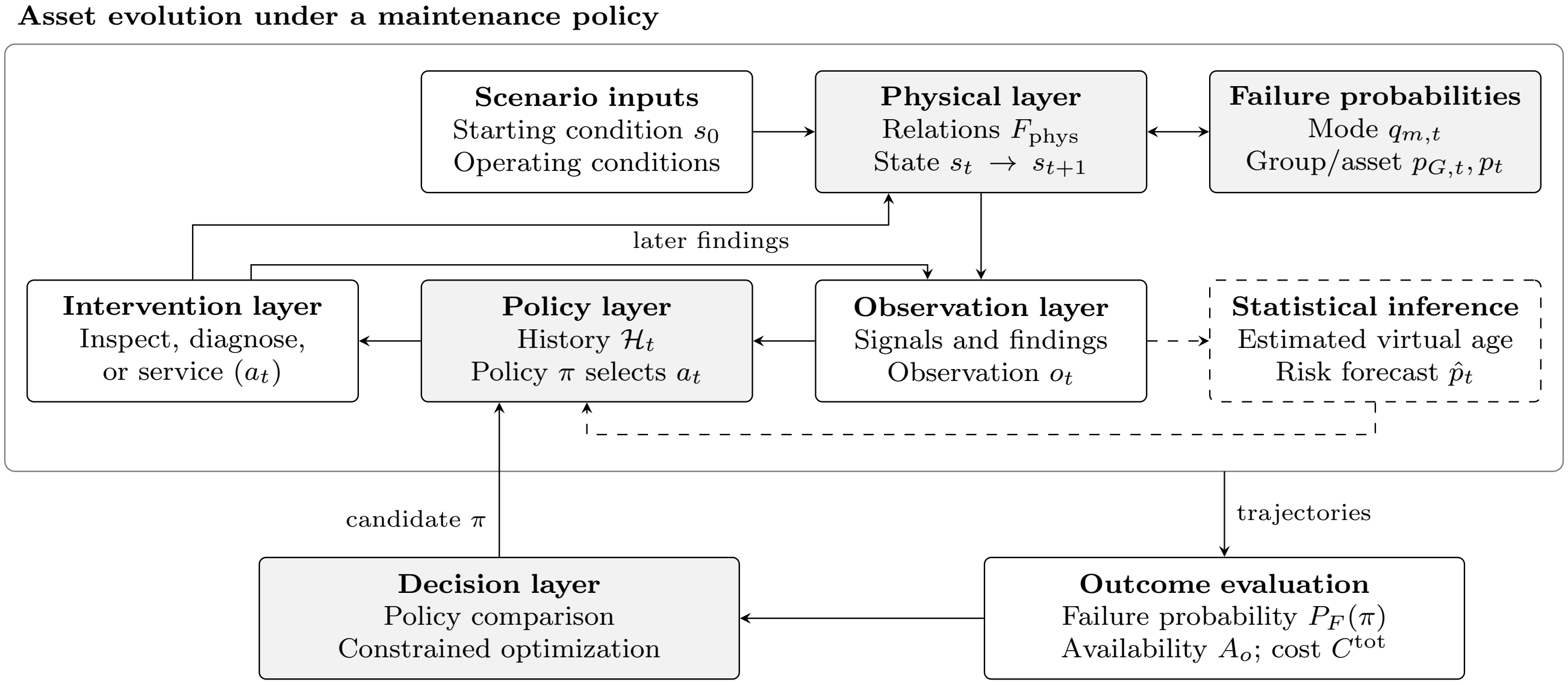
\begin{figure*}[t]
\centering
\resizebox{0.95\textwidth}{!}{%
\begin{tikzpicture}[
  box/.style={draw, rounded corners=2pt, align=center, font=\footnotesize,
    text width=3.12cm, minimum height=1.25cm, inner sep=4pt},
  >=stealth]
\draw[black!50, rounded corners=3pt] (-1.93,-3.49) rectangle (14.08,0.9);
\node[anchor=south west, font=\footnotesize\bfseries] at (-1.93,0.92)
  {Asset evolution under a maintenance policy};

\node[box] (scenario) at (4.05,0)
  {\textbf{Scenario inputs}\\ Starting condition $s_0$\\ Operating conditions};
\node[box, fill=black!5] (physical) at (8.1,0)
  {\textbf{Physical layer}\\ Relations $F_{\mathrm{phys}}$\\ State $s_t\to s_{t+1}$};
\node[box, fill=black!5] (failure) at (12.15,0)
  {\textbf{Failure probabilities}\\ Mode $q_{m,t}$\\ Group/asset $p_{G,t},p_t$};
\node[box] (intervention) at (0,-2.15)
  {\textbf{Intervention layer}\\ Inspect, diagnose,\\ or service ($a_t$)};
\node[box, fill=black!5] (policy) at (4.05,-2.15)
  {\textbf{Policy layer}\\ History $\mathcal H_t$\\ Policy $\pi$ selects $a_t$};
\node[box] (observation) at (8.1,-2.15)
  {\textbf{Observation layer}\\ Signals and findings\\ Observation $o_t$};
\node[box, dashed] (inference) at (12.15,-2.15)
  {\textbf{Statistical inference}\\ Estimated virtual age\\ Risk forecast $\hat p_t$};

\node[box, text width=4.65cm, fill=black!5] (decision) at (3.15,-5)
  {\textbf{Decision layer}\\ Policy comparison\\ Constrained optimization};
\node[box, text width=4.65cm] (evaluation) at (10.6,-5)
  {\textbf{Outcome evaluation}\\ Failure probability $P_F(\pi)$\\ Availability $A_o$; cost $C^{\mathrm{tot}}$};

\draw[->] (scenario.east) -- (physical.west);
\draw[<->] (physical.east) -- (failure.west);
\draw[->] (physical.south) -- (observation.north);
\draw[->] (observation.west) -- (policy.east);
\draw[->, dashed] (observation.east) -- (inference.west);
\draw[->, dashed] (inference.south) -- ++(0,-0.33) -| (policy.south);
\draw[->] (policy.west) -- (intervention.east);
\draw[->] (intervention.north) -- ++(0,0.56) -| ([xshift=-0.95cm]physical.south);
\draw[->] ([xshift=0.6cm]intervention.north) -- ++(0,0.15) -|
  node[pos=0.34, above, font=\scriptsize] {later findings}
  ([xshift=-0.55cm]observation.north);

\draw[->] (decision.north) --
  node[near start, left, font=\scriptsize] {candidate $\pi$}
  ([xshift=-0.9cm]policy.south);
\draw[->] (10.6,-3.49) --
  node[midway, right, font=\scriptsize] {trajectories}
  (evaluation.north);
\draw[->] (evaluation.west) -- (decision.east);
\end{tikzpicture}}
\caption{IAM formulation and policy assessment. Scenario inputs condition
physical evolution and may affect observations. Physical relations determine
dependent quantities whether or not they are monitored. One-step mode failure
probabilities $q_{m,t}$ combine into group and asset failure probabilities
$p_{G,t}$ and $p_t$. Condition signals and
inspection findings inform later maintenance decisions; optional inference yields a
risk forecast $\hat p_t$. The policy selects actions from available history,
without direct access to latent ages. Service can change virtual age through
the retained-age factor $\phi_m(a_t)$. Outcome measures compare
policies over simulated trajectories and can guide constrained optimization.
Dashed arrows show optional inference.}
\label{fig:architecture}
\end{figure*}

%% file: sections/iam_math.tex
\subsection{Asset State and Initialization}\label{sec:iam}

We define the Industrial Asset Model (IAM) as a controlled Markov state
process~\cite{puterman1994mdp} with partial observations: the next state depends
on the current state, the chosen action, and the operating scenario, while
observations reveal only part of that state. It represents the evolution of an
industrial asset under scheduled operation, maintenance interventions, and stochastic failure.
The transition and observation laws are conditional on exogenous scenario input
$\zeta_t$, which can specify three facets of service conditions:
(i) operating duty and use, described by the operating schedule and load
profile, with realized runtime and cycles accumulated as exposure; (ii) ambient
and other environmental conditions, such as ambient temperature, humidity, or
airborne contaminants; and (iii) process conditions, such as the temperature,
pressure, flow, or composition of material handled.
The scenario may also include demand inputs. These categories are asset-dependent:
for example, load can be represented as operating duty or as a process input,
depending on how it enters the asset model.

Scenario paths may be specified from operating records, control schedules,
environmental histories or forecasts, process measurements, or hypothetical
conditions. A simulation run conditions on the supplied scenario path;
alternative paths can represent uncertainty about future conditions. Scenario
inputs can affect asset evolution whether or not they are monitored.
A commanded setting, such as valve position, can differ from its measured
realization. The maintenance policy can use only scenario information available
at decision time through the decision history $\mathcal H_t$. Here
the policy selects maintenance tasks; operating settings are specified by the
scenario or operating-schedule law. Joint optimization of operation and
maintenance would require an expanded action set and transition law.

The asset state and related notation are summarized in Table~\ref{tab:notation-physics}.

\begin{table*}[t]
\centering
\renewcommand{\arraystretch}{1.15}
\caption{Asset State and Model Notation}
\label{tab:notation-physics}
\begin{tabular}{p{0.22\textwidth}p{0.72\textwidth}}
\toprule
Symbol & Meaning \\
\midrule
$t,\,\Delta t$ & Time index and time-step length \\
$T_{\max}$ & Number of simulated intervals and index of the terminal state \\
$m,\,M$ & Failure mode index and number of failure modes \\
$s_t$ & Asset state, $(\mathbf v_t,T_t,H_t,u_t,f_t,d_t,z_t)$ \\
$\mathbf v_t,\ v_{m,t}$ & Latent virtual-age vector and its entry for failure mode $m$ \\
$T_t$ & Effective cumulative age (operating wear + idle deterioration) \\
$H_t$ & Accumulated operating hours since commissioning \\
$u_t \in \{0,1\}$ & Operating schedule indicator (1 = scheduled on, 0 = scheduled off) \\
$f_t \in \{0,1\}$ & Failure indicator (1 = required function lost) \\
$d_t \in \{0,1\}$ & Downtime indicator (1 = unavailable because of failure or maintenance) \\
$z_t \in \{0,1,\ldots,M\}$ & Simulated failure-mode label (0 = not failed; $m>0$ = assigned mode) \\
$s_t^{\mathrm{lat}}$ & Latent age components of $s_t$, $(\mathbf v_t,T_t)$ \\
$s_t^{\mathrm{obs}}$ & Reported fields $(H_t,u_t,d_t,\widehat f_t,\widehat z_t)$; unavailable entries are marked explicitly \\
$\widehat f_t,\ \widehat z_t$ & Reported failure status and mode label; either may be unavailable \\
$\mathbf Y_t^{\mathrm{ind}},\mathbf Y_t^{\mathrm{dep}}$ & Physical quantities specified independently of, or derived by, a physical relation \\
$\mathbf X_t$ & Available generated and physically derived observed variables \\
$o_t,\ g_\theta$ & Observation vector received by the policy and its conditional law \\
$b_t$ & Auxiliary state for temporal dependence in observations and reports \\
$\theta$ & Model parameters indexing the transition and observation laws \\
$F_{\mathrm{phys}}$ & Deterministic physical relation; also used to derive observations when its inputs are reported \\
$P_\theta$ & Transition law: distribution of next state $s_{t+1}$ given $s_t$, action $a_t$, and scenario $\zeta_t$ \\
$\zeta_t$ & Exogenous scenario input for interval $t$, such as operating load, ambient conditions, or process inputs \\
\bottomrule
\end{tabular}
\end{table*}

At discrete time $t=0,1,\ldots$ with time-step length $\Delta t$,
the state of the asset is
\begin{equation}
s_t = (\mathbf v_t, T_t, H_t, u_t, f_t, d_t, z_t),
\label{eq:asset-state}
\end{equation}
where:
\begin{itemize}
    \item $\mathbf v_t=(v_{1,t},\dots,v_{M,t})$ collects the \emph{virtual ages} of the $M$ failure modes, following the virtual-age repair framework~\cite{kijima1989,doyen2004}. Each age accumulates operating exposure and is adjusted by the maintenance law in \eqref{eq:virtual-age-update}. When $M=1$, write $v_t=v_{1,t}$.
    \item $T_t$ is the \emph{effective cumulative age}, reflecting both operating wear and idle deterioration; unlike the failure mode-specific virtual ages, it is not reduced by maintenance in this basic model.
    \item $H_t$ is the \emph{accumulated operating hours} since commissioning.
    \item $u_t \in \{0,1\}$ is the \emph{operating schedule indicator}. The value $1$ means
          the asset is scheduled on, even if it is unavailable.
    \item $f_t \in \{0,1\}$ is the \emph{failure indicator}. The value $1$ means the asset
          has lost its required function. With $f_t=0$, the asset can still show degradation
          or an incipient fault.
    \item $d_t \in \{0,1\}$ is the \emph{downtime indicator}. The value $1$ means the asset
          is unavailable because of failure or maintenance.
    \item $z_t\in\{0,1,\dots,M\}$ is the \emph{simulated failure-mode label}. The value $0$ means the asset is outside
          the failed state, and $m>0$ identifies the mode assigned to a simulated failure.
          The reported label $\widehat z_t$ can remain unavailable until diagnosis.
\end{itemize}
Feasible states satisfy $f_t=1\Rightarrow(d_t=1,\ z_t\in\{1,\dots,M\})$
and $f_t=0\Rightarrow z_t=0$. A maintenance outage can have $d_t=1$
while $f_t=0$. The schedule and downtime flags describe different things:
$u_t=0,d_t=0$ means scheduled idle and available;
$u_t=1,d_t=0$ means scheduled on and available; and $d_t=1$ means
unavailable whether $u_t=0$ or $u_t=1$. Thus a failure or maintenance outage
can continue during scheduled idle time, with $u_t=0,d_t=1$.

Virtual ages are latent modeling constructs that summarize deterioration and
the assumed effects of maintenance~\cite{kijima1989,doyen2004}. They are not
directly measured physical ages. Their values belong to the underlying asset
model; the observation and maintenance policy interfaces do not expose them
as measured inputs.

The initial state $s_0$ belongs to the state space of \eqref{eq:asset-state}. Commissioning is represented by
($\mathbf v_0=0$, $T_0=H_0=0$, $f_0=d_0=0$, and $z_0=0$). The scenario specifies $u_0$.
For an asset already in service, the starting condition is an input to the
framework. The application supplies any estimates of latent state.
Both commissioning and in-service initial states use the same transition law
conditional on $s_0$.

An observation model with temporal dependence also requires an initial
auxiliary state $b_0$. The physical and
auxiliary states together determine the state of the full stochastic process.

At each decision time, the maintenance policy receives available information
and selects a maintenance action. The transition law describes how the state
evolves. Repeated transitions under the policy give the trajectory used for
evaluation.

%% file: sections/asset_failure_model.tex
\subsection{Failure Probabilities and State Transitions}
\label{sec:failure_model}

The state transition uses the current asset state and selected maintenance
action. We first define failure probabilities and the failure-mode label. We then
give the general transition structure.

\subsubsection{Failure Probabilities and Failure-Mode Label}

Each failure mode has a probability function. Let
$\xi_{m,t}$ collect the state components and scenario inputs relevant to failure mode $m$.
For an age-dependent law, these inputs include its latent virtual age $v_{m,t}$;
they can also include effective cumulative age $T_t$ and service conditions.
Let $E_{m,t}=1$ mean that mode $m$ would trigger functional failure during
$t\to t+1$ if the asset is functional at $t$, whether or not another mode
also triggers.
The model supplies
\begin{equation}
\begin{aligned}
q_{m,t}&=Q_m(\xi_{m,t};\theta_m)\\
&=\Pr(E_{m,t}=1\mid f_t=0,\xi_{m,t};\theta_m),
\end{aligned}
\label{eq:mode-risk}
\end{equation}
where $q_{m,t}\in[0,1]$ and $\theta_m$ denotes mode-specific parameters. An aggregation
function $\mathcal{C}$ maps the mode probabilities to the one-step probability of any failure
given that the asset is outside the failed state at the start of the step:
\begin{equation}
p_t=\mathcal{C}(q_{1,t},\dots,q_{M,t}).
\label{eq:asset-risk}
\end{equation}
In the single-mode case, $p_t=q_{1,t}$.

Operating duty, ambient conditions, and process conditions can affect a mode's
failure probability through its inputs or calibrated parameters. A law used
outside its calibration conditions requires separate justification.

Mode-specific trigger events can coincide within a step; $q_{m,t}$ is their
state-conditional marginal probability, before aggregation into a single asset
failure event and simulated failure-mode label.
The probabilities $q_{m,t}$ and $p_t$ govern the physical failure transition
conditional on the modeled state. They are distinct from observed condition
signals and from the decision-time forecast $\hat p_t$ formed from available
information.

The notation used by the transition and failure model is summarized in
Table~\ref{tab:notation-failure}.

For conditionally independent mode-trigger events, one aggregation is
\begin{equation}
p_t=1-\prod_{m=1}^{M}(1-q_{m,t}).
\label{eq:independent-risk}
\end{equation}
For dependent events, $\mathcal C$ must reflect their joint law; marginal
probabilities alone do not determine $p_t$.

\paragraph{Failure probabilities for groups of failure modes.}
For reporting, a subset $G$ of modes can represent a component or a failure
mechanism. Its one-step failure probability $p_{G,t}$ is the probability that
at least one mode in $G$ triggers, conditional on a functional asset at $t$.
The same aggregation assumptions used for $p_t$ apply to each group. Groups
can share modes, and their trigger events can occur together. Adding group
probabilities can therefore double count events.

When a new failure occurs, the transition assigns one label
$z_{t+1}\in\{1,\dots,M\}$ under a specified conditional distribution.
The marginal probabilities $q_{m,t}$ do not by themselves determine this
distribution when mode triggers can coincide. The label law is part of an
asset-specific model. A group trigger probability and the probability of a
particular assigned label are different quantities.

The formulation requires valid failure-probability functions $Q_m$ but does not
prescribe a particular curve or degradation process.

\begin{table*}[t]
\centering
\renewcommand{\arraystretch}{1.12}
\caption{Failure-Probability Notation}
\label{tab:notation-failure}
\begin{tabular}{p{0.34\textwidth}p{0.58\textwidth}}
\toprule
Symbol & Meaning \\
\midrule
$m,\ M$ & Failure mode index and number of failure modes \\
$q_{m,t},\ Q_m$ & One-step probability for mode $m$ and its risk function \\
$p_t$ & State-conditional one-step probability of any failure, given $f_t=0$ \\
$G,\ p_{G,t}$ & Mode subset and its one-step probability of at least one failure \\
$\hat p_t$ & Optional one-step failure-risk forecast from available decision history \\
$\mathcal C$ & Rule aggregating mode-specific probabilities \\
$z_t$ & Failure-mode label (0 = outside failed state, $m$ = mode $m$) \\
$f_t,\ d_t$ & Failure and downtime indicators \\
\bottomrule
\end{tabular}
\end{table*}

The risk functions govern entry into the failed state. Condition observations provide
information about degradation and can appear before functional failure. The transition
rules below specify how maintenance changes the state used to evaluate future risk.

\input{sections/maintenance}

%% file: sections/maintenance.tex
\subsubsection{State Transition Dynamics}
\label{sec:maintenance}

The physical dynamics are described by the transition kernel
\begin{equation}
s_{t+1}\sim P_\theta(\cdot\mid s_t,a_t,\zeta_t),
\label{eq:asset-transition-kernel}
\end{equation}
which specifies the distribution of the next physical state given the current
state, selected action, and scenario input. The observation $o_t$ informs the
choice of $a_t$.

\paragraph{Virtual age and rejuvenation.}
For failure mode $m$, let $\Delta_{\mathrm{op}}$ be the actual operating time
in interval $t$. Let $\phi_m(a_t)$ be the fraction of virtual age retained
after accounting for that exposure. The update follows Kijima's Model~II for
imperfect repair~\cite{kijima1989,doyen2004}.
\begin{equation}
v_{m,t+1}=\phi_m(a_t)\bigl(v_{m,t}+\Delta_{\mathrm{op}}\bigr),
\qquad 0\leq\phi_m(a_t)\leq1.
\label{eq:virtual-age-update}
\end{equation}
A factor of zero resets the mode's virtual age. A factor of one retains
the full age after exposure. A service action can restore function while
retaining some or all of the virtual age. For no service, including an
information-gathering action alone, $\phi_m(a_t)=1$.

\paragraph{Other state components.}
An asset-specific model supplies the laws for operation, cumulative exposure,
failure, restoration, and downtime. For an asset outside the failed state,
the probability of a new failure during the interval is $p_t$, evaluated from
the starting state and scenario. Maintenance affects later one-step risks
through the next state. The transition kernel must assign probability only
to feasible next states.

%% file: sections/observed_variables.tex
\subsection{Observations and Statistical Inference}
\label{sec:observation}

A maintenance policy selects an action from the tasks available to the asset. Its
inputs include reported state fields, observed variables, and optional inspection outcomes.

\subsubsection{Information Available for Maintenance Decisions}
\label{sec:policy-information}

The information available to the decision-maker depends on the reporting assumptions for
the asset. The age components are latent,
\[
s_t^{\mathrm{lat}} = (\mathbf v_t,T_t),
\]
and the reported state fields are
\[
s_t^{\mathrm{obs}} = (H_t,u_t,d_t,\widehat f_t,\widehat z_t).
\]
The first three fields represent reported operating hours, schedule, and
downtime. The observation law specifies when failure status $\widehat f_t$
and mode $\widehat z_t$ are available.

An observation law assigns probabilities to reports and signals given the
asset state, scenario, and observation memory. Some variables are specified
independently under their own law and can feed physical relations that derive
other observations. Here ``independent'' refers to variables reported under
their own law; it does not mean physically or statistically independent. For a
generated variable $i$, its
conditional law is
\[
X_{i,t}^{\mathrm{ind}}\sim G_{\psi_i}(\cdot\mid \xi^{\mathrm{obs}}_{i,t}),
\]
where $\xi^{\mathrm{obs}}_{i,t}$ includes the relevant asset condition, scenario,
and observation memory when the signal has temporal dependence, and $\psi_i$
contains its law's parameters. Separate conditional laws for individual
variables do not specify dependence among them; correlated variables require
a joint observation law. The model can represent processed observations.
The maintenance policy uses these variables along with the reported state
fields and past actions in the decision history $\mathcal H_t$.

A condition signal is a measured or processed observation, such as vibration
amplitude or leak rate, that can provide evidence about asset condition.
A signal can carry information about one or more failure modes. Its value
is an observation, distinct from latent age and from the failure
probabilities $q_{m,t}$ and $p_t$.

The policy receives the observation vector $o_t$, a partial, potentially noisy
view of the asset state $s_t$ under the current scenario. It contains reported
state fields $s_t^{\mathrm{obs}}$, inspection findings $\delta_t$, and observed
variables $\mathbf X_t$. Its conditional law is
\begin{equation}
o_t \sim g_\theta(\cdot\mid s_t,b_t,\zeta_t).
\label{eq:observation-law}
\end{equation}
The symbol $\sim$ means ``is distributed according to,'' and the dot in
$g_\theta(\cdot\mid s_t,b_t,\zeta_t)$ stands for a possible value of the
complete observation vector.
The inspection findings and observed variables are additional to the reported
state fields; they are not entries of the asset state $s_t$.
The findings $\delta_t$ are optional. The law $g_\theta$ combines reported
fields, findings, and observed variables under the specified scenario input.
When the law needs memory, $b_t$ represents that memory and the asset-specific
model supplies its dynamics. Otherwise the law depends on $s_t$ and $\zeta_t$.
Dependence of $g_\theta$ on latent ages specifies how condition affects the
distribution of signals; it does not make those ages observable. Neither
$\mathbf v_t$ nor $T_t$ is supplied as an observed state field or condition
measurement in $o_t$.
An observed signal in $\mathbf X_t$ or inspection finding in $\delta_t$
can inform a maintenance decision before failure. A reported failure
$\widehat f_t$ instead concerns a realized loss of function. None of these
observations is the state-conditional failure probability $p_t$; a policy
may use a signal directly or infer a risk forecast from its history.

The analyst chooses which candidate variables to monitor. Let
$\mathcal{I} \subseteq \{1,\dots,N\}$ denote the set of independently generated variables
available to the policy, where $N$ is the number of candidate variables. Each available
variable has a cost $c_i$ per interval, such as data handling or diagnostic effort.
The observation contains the selected generated inputs $X_{i,t}^{\mathrm{ind}}$ for
$i\in\mathcal I$ and any selected variables derivable from those inputs.
The reward charges an observation cost for the chosen set:
$C_{\mathrm{obs}}(\mathcal{I})=\sum_{i\in\mathcal{I}}c_i$.

Physical relations for derived observations are defined below.
\input{sections/physical_relations}

\subsubsection{Inference from Observations}
\label{sec:va-estimator}

Let $\mathcal H_t$ denote the information available when the policy chooses
$a_t$. For $t\geq1$, its observation--action sequence is
$o_0,a_0,o_1,a_1,\ldots,a_{t-1},o_t$: the current observation $o_t$ is
available, and the current action $a_t$ has yet to be chosen. The history
starts with $o_0$ at $t=0$. It can also include scenario information
available at the decision time.

Inputs to the maintenance policy and its admissibility rule must be derived
from $\mathcal H_t$. The underlying latent ages and state-conditional failure probability
$p_t$ are not supplied directly. Any virtual-age estimate or risk forecast
used for decision support must be inferred from the available history under
the specified model; an estimate is not a direct observation of latent state.

Virtual age can be estimated when an available signal carries enough information about
the associated mode. The estimator depends on the observation law and its calibration.
For an asset known to be outside the failed state, the one-step forecast
averages the state-conditional failure probability $p_t$ over the inferred
condition distribution.
\begin{equation}
\hat p_t
  := \Pr_\theta(f_{t+1}=1\mid f_t=0,\mathcal H_t)
  = \mathbb{E}_\theta[p_t\mid f_t=0,\mathcal H_t].
\label{eq:risk-forecast}
\end{equation}
The average reflects uncertainty about the asset's current condition and
any scenario inputs not yet available to the policy. The forecast
$\hat p_t$ is a quantity for decision support; the transition still
uses $p_t$ evaluated from the modeled physical state.

\subsection{Policy Layer and Interventions}
\label{sec:policy}

For each asset, $\mathcal A$ lists the maintenance tasks it supports, including no
action. The categories include inspection (including standalone diagnostics),
scheduled preventive maintenance (PM), condition-based maintenance (CBM),
corrective maintenance (CM), and asset replacement.

The action set $\mathcal A$ is fixed for an asset model, but the admissible
actions at a decision time may depend on the information then available. Let
\[
\mathcal A_t(\mathcal H_t)\subseteq\mathcal A
\]
contain the actions allowed by the asset's maintenance and operational
constraints. Since the policy sees $\mathcal H_t$ rather than the latent
physical state, admissibility depends only on information available at the
decision time.

\subsubsection{Diagnostics}
Inspection checks for evidence of a fault. Diagnostics investigate the affected
component, failure mode, or cause. Standalone diagnostic tasks belong to the
inspection category. Their findings enter the observation law, and diagnosis
may identify a reported failure mode. Information-gathering alone does not
rejuvenate virtual age.

An action can combine diagnosis with restoration.

\subsubsection{Action Selection}
A candidate maintenance policy fixes the decision rule over the evaluation
horizon. Its actions can vary with the observed history along each trajectory.
A deterministic maintenance policy selects
\begin{equation}
a_t=\pi(\mathcal H_t)\in\mathcal A_t(\mathcal H_t).
\label{eq:maintenance-policy}
\end{equation}
A randomized maintenance policy draws $a_t\sim\pi(\cdot\mid\mathcal H_t)$ from a
distribution supported on $\mathcal A_t(\mathcal H_t)$. Either type of policy
can produce different actions across trajectories as observations vary.

Policies can use elapsed time, accumulated use, reported condition, or an
inferred forecast. Each policy specifies its own decision rules using the
information in $\mathcal H_t$.

\begin{table}[!htbp]
\centering
\renewcommand{\arraystretch}{1.15}
\caption{Maintenance Policy and Action Notation}
\label{tab:notation-actions}
\begin{tabular}{lp{0.60\linewidth}}
\toprule
Symbol & Meaning \\
\midrule
$\mathcal H_t,\ \pi$ & Available decision history and maintenance policy \\
$\mathcal A$ & Asset-specific set of maintenance actions \\
$\mathcal A_t(\mathcal H_t)$ & Admissible actions given the available decision history \\
$a_t\in\mathcal A_t(\mathcal H_t)$ & Selected admissible action \\
$\phi_m(a_t)$ & Mode-specific retained-age factor in $[0,1]$ \\
\bottomrule
\end{tabular}
\end{table}

\subsubsection{Detection via Inspection and CBM}
\label{sec:detection}

Inspection can reveal signs of degradation before functional failure. This
possibility motivates condition monitoring and CBM~\cite{christer1984,wang2012,nowlan1978,grall2002,jardine2006}.
When inspection is modeled, the observation law $g_\theta$ describes the
findings available to the policy. A finding from an inspection chosen at $t$
enters a later observation when reported; it cannot affect $a_t$. The policy
can then use it for CBM. The asset-specific observation model specifies detection
performance and reporting delays.

%% file: sections/physical_relations.tex
\subsubsection{Physical Relations and Derived Observations}
\label{sec:physics_alignment}

Let $\mathbf Y_t^{\mathrm{ind}}$ collect physical variables specified
independently of a chosen relation, such as operating variables, external
environmental conditions, process inputs, and condition quantities not
derived by that relation. Let
$\mathbf Y_t^{\mathrm{dep}}$ collect the quantities that the
relation determines. For admissible inputs, the physical quantities satisfy
\begin{equation}
\mathbf Y_t^{\mathrm{dep}}
=F_{\mathrm{phys}}\!\left(\mathbf Y_t^{\mathrm{ind}};
\theta_{\mathrm{phys}}\right),
\label{eq:physical-alignment}
\end{equation}
where $F_{\mathrm{phys}}$ collects the applicable physical relations and
$\theta_{\mathrm{phys}}$ their constants or calibrated parameters. These
labels distinguish quantities specified independently of the relation from
its outputs; they do not assert statistical independence. A condition quantity
in $\mathbf Y_t^{\mathrm{ind}}$ may still depend on latent asset condition.
Physical quantities exist whether or not they are monitored. When they affect
asset evolution, the transition or failure-risk law uses them through the
specified state and scenario inputs. External environmental conditions belong
to $\mathbf Y_t^{\mathrm{ind}}$; they are not derived outputs.

Separately, the variables available to the maintenance policy form a selected
observation vector with generated and derived components:
\[
\mathbf X_t=(\mathbf X_t^{\mathrm{ind}},\mathbf X_t^{\mathrm{dep}}).
\]
The underlying physical quantities represented in $\mathbf X_t$ can be any
selected subset of those in $\mathbf Y_t^{\mathrm{ind}}$ and
$\mathbf Y_t^{\mathrm{dep}}$. This is a selection of quantities, not an
assertion that reported values equal physical values: measurements may be
noisy or processed. The superscripts on $\mathbf X_t$ describe how
reported values are produced, rather than which part of $\mathbf Y_t$ they
represent. Inspection findings $\delta_t$ are separate fields of $o_t$.

A commanded setting may be specified by $\zeta_t$; its measured realization
is a distinct observation. Unobserved physical quantities remain outside
$\mathbf X_t$. If the inputs required for a relation are observed, let
$\tilde{\mathbf X}_t^{\mathrm{ind}}$ denote their reported values expressed
in compatible units and in the relation's valid domain. The corresponding
derived observation is
\[
\mathbf X_t^{\mathrm{dep}}
=F_{\mathrm{phys}}\!\left(\tilde{\mathbf X}_t^{\mathrm{ind}};
\theta_{\mathrm{phys}}\right).
\]
The relation must give a unique output for each admissible input. Any domain
projection is an explicit modeling assumption; a large adjustment can
indicate a mismatch between the observation law and the physical relation.
Measurement error in the reported inputs can make $\mathbf X_t^{\mathrm{dep}}$
differ from the underlying $\mathbf Y_t^{\mathrm{dep}}$. Computing a derived
observation adds no separate deterioration update or data-acquisition cost.
A direct sensor reading of a dependent physical quantity is a separate,
independently generated observation with its own error and acquisition cost.
An observed quantity without a specified derivation requires its own
observation law; an unobserved physical quantity need not belong to either
part of $\mathbf X_t$.

The mapping is deterministic in this formulation. If an approximate physical relation is
used, its parameters should be calibrated to the intended operating range; stochastic model
discrepancy would require an additional explicit model and is not included in this basic
formulation.

%% file: sections/operational_kpi.tex
\subsection{Performance and Cost Measures}
\label{sec:kpi}

Let $T_{\max}\geq 1$ be the number of simulated intervals. The action $a_t$ is selected
for $t=0,\dots,T_{\max}-1$, and $s_{T_{\max}}$ is the terminal state. Write the trajectory as
\[
\tau = \bigl(\{(s_t,o_t,a_t)\}_{t=0}^{T_{\max}-1},\,s_{T_{\max}}\bigr).
\]
Each simulation interval uses its starting state for time and cost accounting and its
ending state to identify transitions, including a failure on the last step.
Key performance indicators (KPIs) summarize reliability, availability, and cost over
this horizon.

\subsubsection{Reward and Discounted Return}

The one-step reward combines the value of productive operation with maintenance,
downtime, failure, and observation costs:
\[
\begin{aligned}
R_\theta(s_t, a_t)
&=
\eta_{\mathrm{run}}\, u_t (1 - d_t)(1 - f_t) \\[4pt]
&\quad
- C_{\mathrm{maint}}(a_t) \\[4pt]
&\quad
- C_{\mathrm{down}}\, u_t d_t \\[4pt]
&\quad
- C_{\mathrm{fail}}\, u_t f_t
- C_{\mathrm{obs}}(\mathcal{I}).
\end{aligned}
\]
Here $\eta_{\mathrm{run}}$ is the value of one productive interval, and
$C_{\mathrm{maint}}(a_t)$ is the cost of action $a_t$. The model charges
$C_{\mathrm{down}}$ for each scheduled operating interval that starts in downtime
and $C_{\mathrm{fail}}$ for each scheduled operating interval that starts in the
failed state. Neither charge applies when $u_t=0$; both apply when $u_t=1$ and
both flags are set. The observation cost $C_{\mathrm{obs}}(\mathcal I)$ applies
every interval.
The chosen observation set $\mathcal I$ is fixed for the run.
Action cost is booked when $a_t$ is selected. If an action causes downtime in
$s_{t+1}$, its downtime cost is booked in the following interval when that
interval lies within the evaluation horizon and $u_{t+1}=1$.
Terminal-state downtime adds no downtime cost within this horizon.

The expected discounted return evaluates a supplied maintenance policy over the horizon
$T_{\max}$ and provides one possible objective for policy optimization.
\begin{equation}
J_\theta(\pi)
=
\mathbb{E}_\pi\!\left[
    \sum_{t=0}^{T_{\max}-1} \gamma^{t} R_\theta(s_t,a_t)
\right].
\label{eq:policy-return}
\end{equation}
Here $\gamma\in(0,1]$ is the discount factor; $\gamma=1$ gives the
undiscounted finite-horizon return.

\subsubsection{Trajectory-Based Evaluation}

The discounted return gives one aggregate score. The trajectory measures
below report reliability, availability, and cost separately, following
reliability engineering~\cite{rausand2004reliability} and asset-management
practice~\cite{iso55000}. Under a supplied policy $\pi$, $P_\theta$ and
$g_\theta$ induce a distribution over trajectories. Sample averages of
defined trajectory measures estimate policy-level expectations; comparisons
should report sampling uncertainty.

\subsubsection{Availability Measures}

Time-based measures use the simulated schedule and failure and downtime
indicators. Productive uptime $U$, downtime during scheduled operation $D$,
and operational availability $A_o$ are
\[
\begin{aligned}
U &= \sum_{t=0}^{T_{\max}-1}u_t(1-d_t)(1-f_t)\,\Delta t,\\
D &= \sum_{t=0}^{T_{\max}-1}u_t d_t\,\Delta t,\\
A_o &= \frac{U}{U+D},\qquad U+D>0.
\end{aligned}
\]
Scheduled idle intervals ($u_t=0$) enter neither $U$ nor $D$, including
intervals with $d_t=1$. Downtime includes failure and maintenance outages
during scheduled operation. Since $f_t=1$ implies $d_t=1$ in feasible states,
$U+D=\sum_{t=0}^{T_{\max}-1}u_t\Delta t$: $A_o$ is productive time divided by
scheduled operating time, and is undefined when no operation is scheduled.

\subsubsection{Reliability and Maintainability KPIs}

Let $\mathcal{F}$ denote the state indices at which a new failure is registered:
\[
\mathcal{F} = \{t\in\{1,\dots,T_{\max}\}: f_{t-1}=0,\ f_t=1\}.
\]
This set includes failures on the last simulated transition. A failure already present
at initialization does not count as a new event.

\paragraph{Mean time between failures (MTBF).}
The operating hours accumulated during the simulation are $H_{T_{\max}}-H_0$.
The mean time between failures is
\[
\mathrm{MTBF} = \frac{H_{T_{\max}}-H_0}{|\mathcal{F}|}
\]
when at least one simulated failure occurs. This measure is operating time per failure.

\paragraph{Horizon failure probability.}
The probability of at least one failure over the horizon is
\begin{equation}
P_F(\pi)=\Pr(|\mathcal F|\geq 1).
\label{eq:horizon-failure-probability}
\end{equation}
It measures whether any new failure occurs, and can
respond differently to a change in maintenance policy. This policy-level
outcome differs from the state-conditional one-step failure probability $p_t$ and the
decision-time forecast $\hat p_t$.
For a 7-, 30-, or 90-day assessment, choose $T_{\max}\Delta t$ to match the
reporting horizon and evaluate the resulting policy trajectories. The
one-step probability can change as the asset state and scenario evolve.

\paragraph{Mean time to repair (MTTR).}
For each failure $t_f\in\mathcal F$, let $t_{\mathrm{rep}}(t_f)$ be the first state index
$t>t_f$ at which $f_t=d_t=0$, if observed by $T_{\max}$. Let $\mathcal F_{\mathrm{rep}}$
be the subset with an observed completion. Here time to repair is elapsed time from
failure to restored availability. It includes any time spent waiting for repair.
The mean for completed repairs is
\[
\mathrm{MTTR} =
\frac{1}{|\mathcal F_{\mathrm{rep}}|}
\sum_{t_f\in\mathcal F_{\mathrm{rep}}}\bigl(t_{\mathrm{rep}}(t_f)-t_f\bigr)\Delta t.
\]
Failures without a recorded repair completion by $T_{\max}$ are right-censored:
their repair time exceeds the time remaining in the horizon.
The completed-repair mean is undefined when $\mathcal F_{\mathrm{rep}}$ is empty and
can underrepresent longer repairs. Report the number of censored repairs alongside it.

\subsubsection{Cost Measures}

The total realized cost sums the cost terms in the one-step reward:
\[
\begin{aligned}
C^{\mathrm{tot}}
&=\sum_{t=0}^{T_{\max}-1}\bigl[C_{\mathrm{maint}}(a_t)
 +C_{\mathrm{obs}}(\mathcal I)\\
&\qquad +u_t(C_{\mathrm{down}}d_t+C_{\mathrm{fail}}f_t)\bigr].
\end{aligned}
\]
Cost per operating hour is
\[
\mathrm{CPUH}=\frac{C^{\mathrm{tot}}}{H_{T_{\max}}-H_0},
\]
defined only when operating hours accrue.

%% file: sections/policy_decision.tex
\subsection{Decision Layer}
\label{sec:policy_decision}

\paragraph{Comparative policy assessment}
To compare maintenance policies, specify a baseline and one or more alternatives.
Evaluate each from the same initial condition, using the same model, operating
scenario, and time horizon. Each policy acts on observations generated by
\eqref{eq:observation-law} and selects actions according to
\eqref{eq:maintenance-policy} along its own trajectories. Compare the
horizon failure probability $P_F(\pi)$,
availability, and cost,
and report the sampling uncertainty when these quantities are estimated from
sampled trajectories. Adding or removing
one task while retaining the other rules gives a model-based comparison of that
task's effect within the specified policy and scenario.

\paragraph{Constrained policy optimization}
Candidate policies may differ in PM thresholds on time or accumulated
exposure, inspection frequency, or condition thresholds. The analyst specifies
the allowed policies $\Pi$, the objective, and any requirements. One option
is to maximize the expected discounted return $J_\theta(\pi)$ from
\eqref{eq:policy-return}, subject to a horizon failure-probability limit:
\begin{equation}
\max_{\pi\in\Pi} J_\theta(\pi)
\quad\text{subject to}\quad P_F(\pi)\leq\epsilon,
\label{eq:policy-optimization}
\end{equation}
where $\epsilon$ caps the probability of at least one failure over the
evaluation horizon, defined in \eqref{eq:horizon-failure-probability}. Each candidate
is evaluated using the same trajectory measures. The choice depends on the
assumed dynamics, costs, and scenario.

Over the fixed horizon $T_{\max}$, the model reports multiple policy-level
measures, including expected total cost, $P_F(\pi)$, and expected uptime.
Equation~\eqref{eq:policy-optimization} optimizes one return subject to a
failure-probability constraint. Treating these measures as separate objectives
instead gives a multiobjective problem. Lower cost and failure probability, and higher
uptime are preferred. A feasible policy is Pareto efficient if no other
feasible policy improves one measure without worsening any other. The resulting frontier
depends on the candidate policy class, constraints, and model parameters.

%% file: sections/discussion.tex
\section{Discussion and Conclusions}
\label{sec:discussion}

\subsection{Strengths and Limitations of the Mathematical Framework}

\paragraph{Strengths} Shared transition, observation, and outcome laws allow
policy comparisons from a common modeled starting condition. Separating
state-conditional failure probability $p_t$ from observed signals and forecasts $\hat p_t$
clarifies what a maintenance policy can know. Explicit restoration factors
make repair assumptions visible for
sensitivity analysis; their effect on later risk still depends on the
specified failure law.

\paragraph{Identifying virtual age} Virtual age is a latent, model-defined
summary of deterioration. Different combinations of virtual age and risk model
parameters can explain the same observed failure times. Predictive accuracy on held-out
failures therefore gives evidence about the combined model. It cannot establish the
virtual age of an individual asset at a given time.

Inferring virtual age requires an informative, calibrated observation law and
records that distinguish condition changes from changes in operating context.
Joint estimation of virtual age and model parameters remains an open question.

\paragraph{Dependence among failure modes} The product aggregation in
Section~\ref{sec:failure_model} assumes failure events are independent after
conditioning on the modeled state and scenario. Effects of shared service conditions
omitted from that state, common-cause shocks, or cascading failures can leave
the modes dependent. Their individual probabilities $q_{m,t}$ then do not determine
the probability of any failure or its assigned mode label. Such cases require
additional joint-event assumptions or shared state, with a mode-label law
consistent with the chosen joint law. A future extension could use a
structural causal model~\cite{pearl2009causality} to represent shared causes
and directed propagation among mode states, then derive a joint transition
law for group failure probabilities and failure-mode labels. Grouping modes
by component or mechanism is for reporting and does not define causal links.
A causal extension would require engineering assumptions
about those links and evidence to assess them; it is not specified by the
current marginal mode failure probabilities.

\paragraph{Model assumptions and measures} A coarse time step can
obscure the order of events within an interval. Predictions depend on the assumed
repair effects and on how operating inputs enter the risk law. A change in
service conditions requires a law calibrated for the relevant conditions.
Changes in load profile, ambient conditions, or process conditions
cannot be inferred from an unchanged age-only risk curve. Long maintenance
tasks may require richer state and action models than those specified here.

\subsection{Validation Challenges and Open Questions}

\paragraph{Verification} Simulation methodology distinguishes internal
consistency checks from validation against independent
evidence~\cite{law2015simulation,sargent2013}. Relevant checks include
normalization of probability laws, preservation of feasible states, consistency
of the event order, and agreement with analytical special cases.
These checks establish consistency with the stated assumptions,
rather than agreement with the behavior of a real asset.

\paragraph{Parameter and output validation} Validation concerns both the
parameter values supplied to the model and the predictions and outcomes those
parameters produce. This requires tracing parameter values
to their engineering sources or estimation data, checking their units,
plausible ranges, and operating domain, and assessing sensitivity to uncertain
values. These checks support, but do not replace, comparison of model outputs
with independent observations. The present study specifies the mathematical
formulation and the evidence needed to assess its parameters and results;
asset-specific estimation and empirical validation remain open.

\paragraph{Indirect validation} When controlled equipment trials are impractical,
historical sensor readings, operating records, maintenance work orders, and failure
histories can provide evidence about the model's predictions~\cite{kleijnen1995,sargent2013}.
Predictions can be compared with condition signals, failure timing and modes,
and downtime on assets or periods held out from calibration. Well-documented
service events can also be used to check whether changes
in observable quantities after maintenance agree with the model under similar
operating conditions. Rare failures and incomplete records limit these comparisons.

\paragraph{Evidence for policy comparisons} Maintenance work orders often respond to
signs of degradation that are only partly recorded. Agreement with historical
outcomes provides evidence for prediction under observed conditions. Establishing
whether an alternative maintenance policy would have performed better requires
additional evidence about intervention effects. Empirical validation of the IAM and
the reliability of policy rankings remain open.

\subsection{Outlook}

The IAM can serve as a world model for studying sequential maintenance decisions:
its transition and observation laws relate available evidence and interventions
to future asset condition and outcomes. Sensor observations could inform
estimates of hidden condition and the assessment of subsequent maintenance
options. This connection motivates research toward Physical AI for industrial
maintenance, alongside policy search and learning. Reliable recommendations
would depend on validating the asset dynamics, intervention effects, and policy
comparisons in the intended operating setting.

\subsection{Conclusion}

The IAM provides a mathematical framework for industrial asset maintenance and
policy assessment by connecting physical time dynamics, mode-specific failure
risk, partial observation, maintenance actions, and trajectory outcomes.
Empirical assessment of parameters, predictions, and policy rankings is the next
step toward using the framework for decision support.

%% file: references.bib
@book{puterman1994mdp,
  author    = {Puterman, Martin L.},
  title     = {Markov Decision Processes: Discrete Stochastic Dynamic Programming},
  publisher = {John Wiley \& Sons},
  address   = {New York, NY},
  year      = {1994}
}

@book{rausand2004reliability,
  author    = {Rausand, Marvin and H{\o}yland, Arnljot},
  title     = {System Reliability Theory: Models, Statistical Methods, and Applications},
  edition   = {2nd},
  publisher = {Wiley-Interscience},
  address   = {Hoboken, NJ},
  year      = {2004}
}

@book{pearl2009causality,
  author    = {Pearl, Judea},
  title     = {Causality: Models, Reasoning, and Inference},
  edition   = {2},
  publisher = {Cambridge University Press},
  year      = {2009},
  doi       = {10.1017/CBO9780511803161}
}

@misc{ha2018world,
  author = {Ha, David and Schmidhuber, J{\"u}rgen},
  title  = {World Models},
  year   = {2018},
  howpublished = {arXiv preprint arXiv:1803.10122},
  eprint = {1803.10122},
  archivePrefix = {arXiv},
  primaryClass  = {cs.LG},
  note = {\url{https://arxiv.org/abs/1803.10122}}
}

@techreport{grieves2014digitaltwin,
  author      = {Grieves, Michael},
  title       = {Digital Twin: Manufacturing Excellence through Virtual Factory Replication},
  type        = {White paper},
  institution = {Michael W. Grieves, LLC},
  year        = {2014},
  url         = {https://theengineer.markallengroup.com/production/content/uploads/2014/12/Digital_Twin_White_Paper_Dr_Grieves.pdf}
}

@misc{iso55000,
  author = {{International Organization for Standardization}},
  title  = {{ISO 55000:2024}: Asset Management --- Vocabulary, Overview and Principles},
  year   = {2024}
}

@article{barlow1960,
  author  = {Barlow, Richard and Hunter, Larry},
  title   = {Optimum Preventive Maintenance Policies},
  journal = {Operations Research},
  year    = {1960}, volume = {8}, number = {1}, pages = {90--100},
  doi     = {10.1287/opre.8.1.90}
}

@article{dekker1996,
  author  = {Dekker, Rommert},
  title   = {Applications of Maintenance Optimization Models: A Review and Analysis},
  journal = {Reliability Engineering \& System Safety},
  year    = {1996}, volume = {51}, number = {3}, pages = {229--240},
  doi     = {10.1016/0951-8320(95)00076-3}
}

@article{wang2002,
  author  = {Wang, Hongzhou},
  title   = {A Survey of Maintenance Policies of Deteriorating Systems},
  journal = {European Journal of Operational Research},
  year    = {2002}, volume = {139}, number = {3}, pages = {469--489},
  doi     = {10.1016/S0377-2217(01)00197-7}
}

@article{grall2002,
  author  = {Grall, Antoine and B{\'e}renguer, Christophe and Dieulle, Laurence},
  title   = {A Condition-Based Maintenance Policy for Stochastically Deteriorating Systems},
  journal = {Reliability Engineering \& System Safety},
  year    = {2002}, volume = {76}, number = {2}, pages = {167--180},
  doi     = {10.1016/S0951-8320(01)00148-X}
}

@article{dejonge2020,
  author  = {de Jonge, Bram and Scarf, Philip A.},
  title   = {A Review on Maintenance Optimization},
  journal = {European Journal of Operational Research},
  year    = {2020}, volume = {285}, number = {3}, pages = {805--824},
  doi     = {10.1016/j.ejor.2019.09.047}
}

@article{alaswad2017,
  author  = {Alaswad, Suzan and Xiang, Yisha},
  title   = {A Review on Condition-Based Maintenance Optimization Models for Stochastically Deteriorating System},
  journal = {Reliability Engineering \& System Safety},
  year    = {2017}, volume = {157}, pages = {54--63},
  doi     = {10.1016/j.ress.2016.08.009}
}

@article{kijima1989,
  author  = {Kijima, Masaaki},
  title   = {Some Results for Repairable Systems with General Repair},
  journal = {Journal of Applied Probability},
  year    = {1989}, volume = {26}, number = {1}, pages = {89--102},
  doi     = {10.2307/3214319}
}

@article{doyen2004,
  author  = {Doyen, Laurent and Gaudoin, Olivier},
  title   = {Classes of Imperfect Repair Models Based on Reduction of Failure Intensity or Virtual Age},
  journal = {Reliability Engineering \& System Safety},
  year    = {2004}, volume = {84}, number = {1}, pages = {45--56},
  doi     = {10.1016/S0951-8320(03)00173-X}
}

@article{jardine2006,
  author  = {Jardine, Andrew K. S. and Lin, Daming and Banjevic, Dragan},
  title   = {A Review on Machinery Diagnostics and Prognostics Implementing Condition-Based Maintenance},
  journal = {Mechanical Systems and Signal Processing},
  year    = {2006}, volume = {20}, number = {7}, pages = {1483--1510},
  doi     = {10.1016/j.ymssp.2005.09.012}
}

@article{christer1984,
  author  = {Christer, A. H. and Waller, W. M.},
  title   = {Delay Time Models of Industrial Inspection Maintenance Problems},
  journal = {Journal of the Operational Research Society},
  year    = {1984}, volume = {35}, number = {5}, pages = {401--406},
  doi     = {10.1057/jors.1984.80}
}

@article{wang2012,
  author  = {Wang, Wenbin},
  title   = {An Overview of the Recent Advances in Delay-Time-Based Maintenance Modelling},
  journal = {Reliability Engineering \& System Safety},
  year    = {2012}, volume = {106}, pages = {165--178},
  doi     = {10.1016/j.ress.2012.04.004}
}

@techreport{nowlan1978,
  author      = {Nowlan, F. Stanley and Heap, Howard F.},
  title       = {Reliability-Centered Maintenance},
  institution = {United Airlines / U.S. Department of Defense},
  year        = {1978}, number = {AD-A066579},
  url         = {https://omdec.com/wikifiles/nowlanHeap.pdf}
}

@article{sargent2013,
  author  = {Sargent, Robert G.},
  title   = {Verification and Validation of Simulation Models},
  journal = {Journal of Simulation},
  year    = {2013}, volume = {7}, number = {1}, pages = {12--24},
  doi     = {10.1057/jos.2012.20}
}

@article{kleijnen1995,
  author  = {Kleijnen, Jack P. C.},
  title   = {Verification and Validation of Simulation Models},
  journal = {European Journal of Operational Research},
  year    = {1995}, volume = {82}, number = {1}, pages = {145--162},
  doi     = {10.1016/0377-2217(94)00016-6}
}

@techreport{sae_ja1011,
  author      = {{SAE International}},
  title       = {{JA1011}: Evaluation Criteria for Reliability-Centered Maintenance (RCM) Processes},
  institution = {SAE International},
  year        = {2024},
  note        = {Recommended Practice JA1011\_202411},
  doi         = {10.4271/JA1011_202411}
}

@misc{iso55001,
  author = {{International Organization for Standardization}},
  title  = {{ISO 55001:2024}: Asset Management --- Asset Management System --- Requirements},
  year   = {2024}
}

@misc{iso13379,
  author = {{International Organization for Standardization}},
  title  = {{ISO 13379-1:2025}: Condition Monitoring and Diagnostics of Machine Systems --- Data Interpretation and Diagnostics Techniques --- Part 1: General Guidelines},
  year   = {2025}
}

@book{moubray1997,
  author    = {Moubray, John},
  title     = {Reliability-Centered Maintenance},
  edition   = {2nd},
  publisher = {Industrial Press},
  address   = {New York, NY},
  year      = {1997}
}

@article{tinga2010,
  author  = {Tinga, Tiedo},
  title   = {Application of Physical Failure Models to Enable Usage and Load Based Maintenance},
  journal = {Reliability Engineering \& System Safety},
  year    = {2010},
  volume  = {95},
  number  = {10},
  pages   = {1061--1075},
  doi     = {10.1016/j.ress.2010.04.015}
}

@book{hastings2021,
  author    = {Hastings, Nicholas Anthony John},
  title     = {Physical Asset Management: With an Introduction to the {ISO} 55000 Series of Standards},
  edition   = {3rd},
  publisher = {Springer},
  year      = {2021},
  doi       = {10.1007/978-3-030-62836-9}
}

@book{reeve2017failure,
  author    = {Reeve, John and Burley, Derek},
  title     = {Failure Modes to Failure Codes},
  publisher = {Reliabilityweb.com},
  year      = {2017},
  isbn      = {9781941872741},
  url       = {https://reliabilitymarketplace.com/products/failure-modes-to-failure-codes-paperback}
}

@techreport{iso14224_2016,
  author      = {{International Organization for Standardization}},
  title       = {{ISO 14224:2016}: Petroleum, Petrochemical and Natural Gas Industries --- Collection and Exchange of Reliability and Maintenance Data for Equipment},
  institution = {International Organization for Standardization},
  year        = {2016},
  url         = {https://www.iso.org/standard/64076.html}
}

@article{nordal2021,
  author  = {Nordal, Helge and El-Thalji, Idriss},
  title   = {Lifetime Benefit Analysis of Intelligent Maintenance: Simulation Modeling Approach and Industrial Case Study},
  journal = {Applied Sciences},
  year    = {2021}, volume = {11}, number = {8}, pages = {3487},
  doi     = {10.3390/app11083487}
}

@article{savolainen2021,
  author  = {Savolainen, Jyrki and Urbani, Michele},
  title   = {Maintenance Optimization for a Multi-Unit System with Digital Twin Simulation: Example from the Mining Industry},
  journal = {Journal of Intelligent Manufacturing},
  year    = {2021}, volume = {32}, pages = {1953--1973},
  doi     = {10.1007/s10845-021-01740-z}
}

@article{gosavi2026,
  author  = {Gosavi, Abhijit and Gosavi, Aparna},
  title   = {A Simulation-Based Digital Twin for Data-Driven Maintenance Scheduling of Risk-Prone Production Lines via Actor Critics},
  journal = {Flexible Services and Manufacturing Journal},
  year    = {2026}, volume = {38}, pages = {219--248},
  doi     = {10.1007/s10696-024-09579-1}
}

@article{dwight2026,
  author  = {Dwight, Richard and Li, Wenxu and van Rooij, Frits and Scarf, Phil},
  title   = {Maintenance Planning Using a Digital Twin: Principles and Case Studies},
  journal = {Reliability Engineering \& System Safety},
  year    = {2026}, volume = {265}, pages = {111496},
  doi     = {10.1016/j.ress.2025.111496}
}

@article{chen2025,
  author  = {Chen, Siyuan and Bekar, Ebru Turanoglu and Bokrantz, Jon and Skoogh, Anders},
  title   = {{AI}-Enhanced Digital Twins in Maintenance: Systematic Review, Industrial Challenges, and Bridging Research--Practice Gaps},
  journal = {Journal of Manufacturing Systems},
  year    = {2025}, volume = {82}, pages = {678--699},
  doi     = {10.1016/j.jmsy.2025.07.006}
}

@article{biswas2026,
  author  = {Biswas, Pranjal and Kim, Thomas Minhyung and Kim, Woo Soo},
  title   = {Integration of Digital Twins and {Physical AI} in Cyber-Physical Systems},
  journal = {Intelligent Systems with Applications},
  year    = {2026}, volume = {30}, pages = {200649},
  doi     = {10.1016/j.iswa.2026.200649}
}

@book{law2015simulation,
  author    = {Law, Averill M.},
  title     = {Simulation Modeling and Analysis},
  edition   = {5th},
  publisher = {McGraw-Hill Education},
  year      = {2015},
  isbn      = {9780073401324}
}
